\documentclass[11pt,a4paper]{article}
\usepackage[T1]{fontenc}
\usepackage{lmodern}
\usepackage{amsmath,amssymb}
\usepackage{graphicx}
\usepackage{booktabs}
\usepackage{microtype}
\usepackage{url}
\usepackage[authoryear,round]{natbib}
\usepackage[margin=25mm]{geometry}
\usepackage{authblk}
\usepackage{parskip}
\usepackage{float}
\usepackage[title]{appendix} 
\title{TY UMa Revisited: An Extended O -- C Analysis of its Period Variations}
\author[1,*]{Ian D. Sharp}
\author[1]{David Pulley}

\affil[1]{British Astronomical Association,
Ossington Chambers, 6/8 Castle Gate,
Newark, Nottingham, NG24 1AX, UK}

\affil[*]{Corresponding author: \texttt{ian.sharp@astro-sharp.com}}\date{}

\begin{document}
\maketitle
\begin{abstract}
\noindent
An extended analysis of the orbital period variations of the W UMa-type eclipsing binary TY UMa is presented, using 410 times of minimum spanning approximately 95 years, including 26 new CCD minima obtained between 2023 and 2025. The two cyclic variations reported by previous investigators, with periods of approximately 51.7 and 10 years and interpreted as possible light-travel-time effects due to additional components, are first reproduced using their published data and then tested against the extended dataset. The more recent observations depart progressively from the predicted 51.7 year variation, indicating that the published model does not adequately describe the longer observational baseline. Since this departure affects the residuals from which the shorter variation is derived, the recent photoelectric and CCD data are independently re-analysed using a newly determined secular trend. A period search of these residuals recovers a modulation with a preferred period of 10.6 years and semi-amplitude of 0.0012464 d, close to the approximately 10 year variation previously reported. Continued observations will be required to establish the nature and long-term stability of these period variations.
\end{abstract}


\section{Introduction}

\begin{figure}[htbp]
  \centering
  \includegraphics[width=0.88\linewidth]{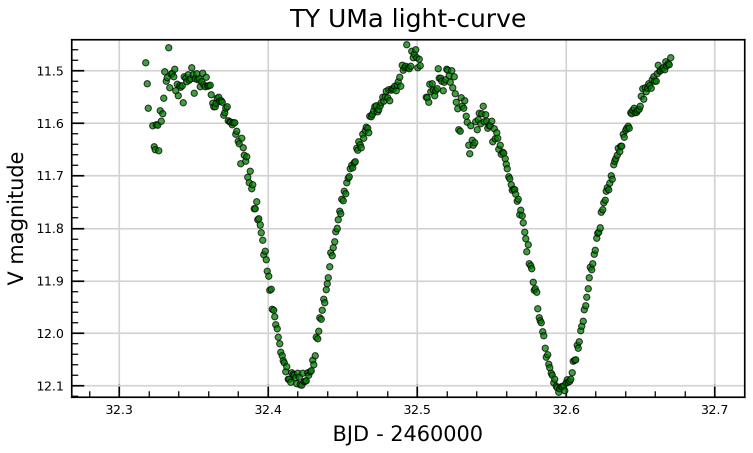}
  \caption{A typical light curve of TY UMa showing a primary followed by a secondary minimum. Taken using a Luminance filter from 2023-03-28 19:30 UTC to 2023-03-29 04:00 UTC -- a span of 8.5 hours. A Starlight Xpress SX694 TRIUS CCD camera was used through a StellaMira 104mm APO refractor operating at F/7.}
  \label{fig:fig1}
\end{figure}

The variability of TY UMa (initially designated as SVS 366) was first reported by \cite{beljawsky1933poulkova}, who identified its rapid brightness variations. Subsequent photographic observations by \cite{zverev1933} established the system as a short-period eclipsing binary with an orbital period of approximately 0.3545 days. Fig.~\ref{fig:fig1} shows a typical light curve of the TY UMa system with a full periodic cycle. The primary eclipse presents a minimum with a flatter bottomed curve than the secondary. The authors have often noticed a greater amount of scatter between primary and secondary eclipses despite the photometric check star remaining at a steady magnitude.

Following 1933 there is a significant gap in the data record and it is not until the early 1960s that observations resume with the transition to photoelectric photometry. Broglia and Conconi collected the first extensive high-precision B- and V-band photoelectric photometry in 1967 - see \cite{BrogliaConconi1981}. They expanded their work in 1983 by publishing a critical, long-term analysis spanning over a decade of photoelectric monitoring \citep{broglia1983seasonal}. They identified a persistent asymmetry in the light curves - specifically unequal heights of the primary and secondary maxima (the O' Connell effect)---which provided early, compelling evidence of pronounced magnetic activity and asymmetric star-spot distributions on the stellar surfaces.

As the observational timeline extended into the 2000s, the focus of TY UMa research shifted heavily toward analysing systematic shifts in its orbital period using the Observed-minus-Calculated (O -- C) method. Operating under the framework of the Applegate mechanism \citep{applegate1992mechanism}, several authors began documenting that TY UMa's period was not constant. \cite{kalimeris2002starspots} and subsequent observers noted that a simple quadratic ephemeris failed to capture the true nature of the O -- C residuals, suggesting that either quasi-cyclical magnetic modulation or gravitational perturbations from an external body were at play.

The most recent detailed period study was undertaken by \cite{li2015active} (hereafter referred to as Li-2015), who combined new CCD minima with an extended compilation of historical timings. Their O -- C analysis indicated a secular period increase together with two cyclic variations, which they interpreted as possible light-travel-time (LTT) effects associated with two additional bodies. On this interpretation TY UMa would form a hierarchical quadruple system.

\section{Observational Data}

The authors have used the Nelson Database of Eclipsing Binary O -- C Files\footnote{https://binaries.boulder.swri.edu/binaries/omc/} for TY UMa as a starting point for collating the historical times of minima as this appears to be the most complete record and contains very recent timings up to 2025 May. We added a further 26 new CCD observations from 2023 January to 2025 May bringing the total number of observations to 410. (See Table \ref{tab:new_ccd}).

\begin{figure}[htbp]
  \centering
  \includegraphics[width=0.88\linewidth]{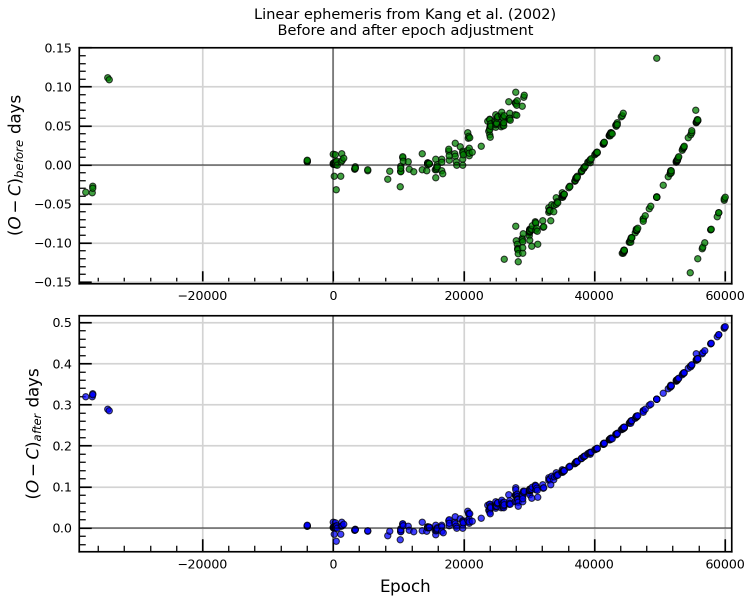}
  \caption{O -- C diagram using the \cite{kang2002period} linear ephemeris applied to the Nelson dataset. Top graph - before epoch adjustment; Bottom graph -- after epoch adjustment.}
  \label{fig:fig2}
\end{figure}

The span of data used in this analysis covers 95 years and, as with other W UMa-type stars with long baselines of data, it can be difficult to correctly assign integer and half-integer epoch numbers to the primary and secondary eclipses with a single linear ephemeris. This process is documented in \cite{kang2002period} where O -- C diagrams are shown before and after the re-allocation of epoch numbers (see their Fig.~\ref{fig:fig2} and 3). \citeauthor{kang2002period} explicitly concluded that a large group of minima had the wrong eclipse type assigned: primary had to become secondary and vice versa.

The linear ephemeris used by \citeauthor{kang2002period} is shown in Eq.~(\ref{eq:eq1}). This ephemeris has been converted from HJD to BJD to match the times of minima in the dataset which have also been converted from HJD to BJD.

\begin{equation}
BTDB = 2439532.49552353 + \ 0.35453954E\
\label{eq:eq1}
\end{equation}

Nelson also applied epoch adjustments in a similar way to \citeauthor{kang2002period} but additionally found accumulated cycle-count ambiguity, which can require whole-cycle changes which he found necessary to make to some of the early photographic observations. Fig.~\ref{fig:fig2} shows the Nelson dataset before and after the epoch adjustments have been applied. It is clear from the bottom graph in Fig.~\ref{fig:fig2} that the reassigned group of early photographic data points now fit well on the overall quadratic trend of the curve. These epoch adjustments are those adopted in Nelson' s compilation and were not determined by the authors fitting to the new dataset.

\begin{figure}[htbp]
  \centering
  \includegraphics[width=0.88\linewidth]{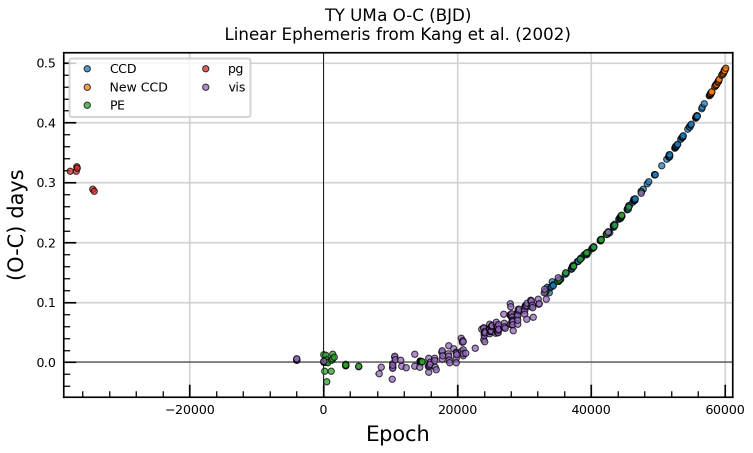}
  \caption{O -- C diagram using the Kang et al (2002) linear ephemeris against the full dataset including the 26 new CCD data points split by type of observation. pg: photographic -red; PE: photoelectric - green; vis: visual - purple; CCD: charged coupled device - light-blue; New CCD -- orange.}
  \label{fig:fig3}
\end{figure}

The new dataset, with the epoch adjustments adopted, is plotted by observation type in Fig.~\ref{fig:fig3}.

\section{Circumbinary Companion Models}

Li-2015 have proposed a secular period increase together with two cyclic variations to minimise the residuals seen in the O -- C diagrams -- the first with a period of 51.7 year and the second a 10 year period. The first task here is to reproduce these models using data from Li-2015, before applying them unchanged to the extended dataset to test how well the subsequent observations follow their predictions.

\subsection{51.7 year LTT}

Putting aside the second cyclic term for the moment, Li-2015 found that a secular quadratic term added to a cyclic term with a period of 51.7 years was required to best fit the \(O - C\) data and reduce the residuals to a minimum. This can be expressed as shown in Eq.~(\ref{eq:eq2}), below, which is a simplified version of the Li-2015 Eq.~(\ref{eq:eq3}).

\begin{equation}
(O - C)_{1} = T_{0} + PE + \frac{\beta}{2}E^{2}\  + \ LTT_{3}(E)
\label{eq:eq2}
\end{equation}

where \(E\) is the epoch, \(P\) the binary period and \(T_{0}\) the time at epoch zero. The term \(\beta/2 E^{2}\) represents the quadratic secular period change, from which Li-2015 derived a continuous period-increase rate of \(dP/dt=5.18\times10^{-7}\ {\rm d\,yr^{-1}}\)   The \(LTT_{3}(E)\ \)term describes the 51.7 year periodic component.

As stated by Li-2015 the 51.7 year term can be expanded - e.g., \cite{irwin1952determination}; \cite{paparo1988high} as Eq.~(\ref{eq:eq3}).

\begin{equation}
\text{LT}\text{T}_{\text{3}}\  = \ A_{3}\left\lbrack \sqrt{1 - e^{2}\ \ }\ sin\ E^{*}\cos\omega\  + \cos E^{*}\sin\omega - e\sin\omega \right\rbrack
\label{eq:eq3}
\end{equation}

and

\[A_{3} = \ \frac{a\sin i}{c\ }\]

where \(a\sin i_{\ \ }\)is the projected semi-major axis of the eclipsing binary' s orbit about the centre of mass of the system, \(e\) is the eccentricity, \(\omega\ \)the argument of periastron, \(i\) the orbital inclination and \(c\ \)the speed of light. Note that \(E^{*}\ \)is the eccentric anomaly -- not to be confused with the epoch number.

To calculate \(E^{*}\), the eccentric anomaly, it is necessary to first calculate the mean anomaly \(M\) as follows:

\[M = 2\pi\frac{t - T_{p}}{P}\]

where \(M\) is the mean anomaly, \(P\) is the orbital period of the proposed companion, \(t\) is the time of minimum and \(T_{p}\) is the time of periastron passage. Then solve for \(E^{*}\) using Kepler's equation which is expressed as follows:

\[E^{*} - e\sin{E^{*} = M}\]

The authors used an iterative algorithm written in Python based on the Newton-Raphson method.

\begin{figure}[htbp]
  \centering
  \includegraphics[width=0.88\linewidth]{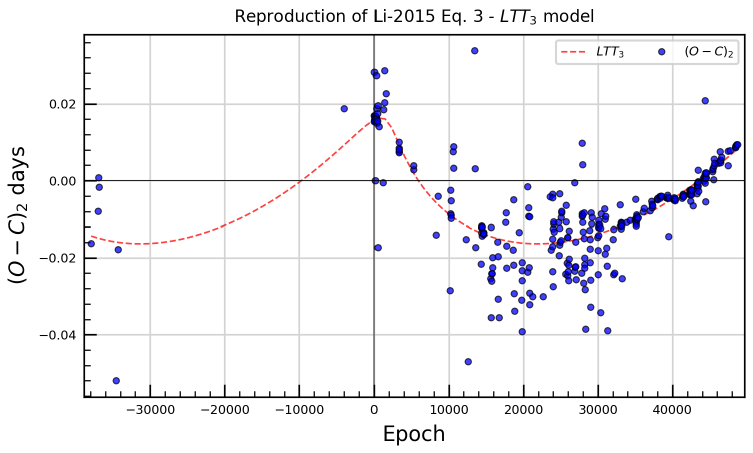}
  \caption{A reproduction of the middle panel of Fig.~5 from Li-2015, using their published dataset and the parameters from their Table 4. Red-dashed line: Li-2015 LTT3 model.}
  \label{fig:fig4}
\end{figure}

The constant \(- e\sin\omega\) term appearing in the first expression of Eq.~(\ref{eq:eq3}) of Li-2015 is absent from their second expression. Since this term is constant for fixed orbital parameters, it may be absorbed into the fitted reference epoch without affecting the shape or periodicity of the LTT variation. The latter form was therefore adopted here. Fig.~\ref{fig:fig4} shows the resulting reconstruction of the Li-2015 51.7 year LTT solution using their published dataset.

\begin{figure}[htbp]
  \centering
  \includegraphics[width=0.88\linewidth]{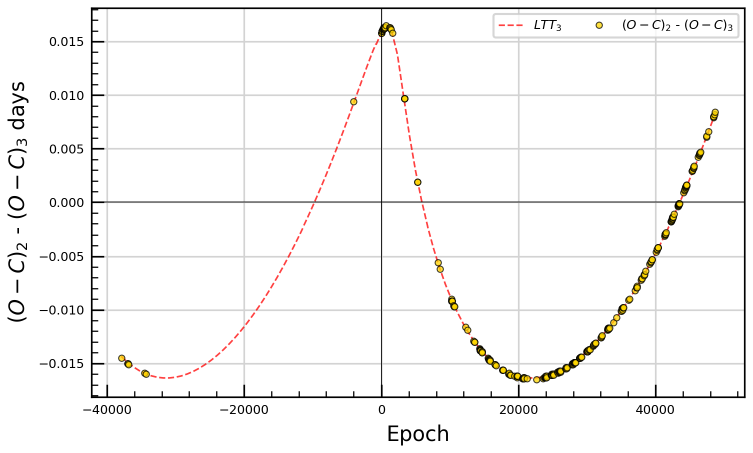}
  \caption{$(O-C)_2$ minus $(O-C)_3$ values from the machine-readable data accompanying Li-2015, together with the $LTT_3$ model (red-dotted line) calculated using the form of Eq.~(3) in which the constant $-e\sin\omega$ term is absorbed into the reference epoch.}
  \label{fig:fig5}
\end{figure}

As a further check, the calculated LTT3 curve was compared directly with the values obtained by subtracting the Li-2015 machine-readable (O -- C)\textsubscript{3} residuals from their (O -- C)\textsubscript{2} values. As shown in Fig.~\ref{fig:fig5} these values lie directly on the calculated LTT3 curve, confirming the reproduction of the model represented by their numerical data.

\begin{figure}[htbp]
  \centering
  \includegraphics[width=0.88\linewidth]{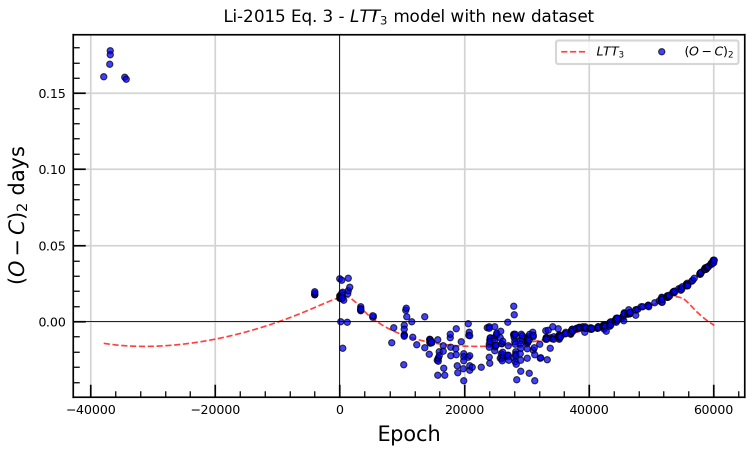}
  \caption{The equivalent of Fig.~\ref{fig:fig4} but plotted using the new, extended dataset.}
  \label{fig:fig6}
\end{figure}

Now that the precise formulation of the Li-2015 model has been established the next phase of this analysis moves on to applying the new, extended dataset to the model which is shown in Fig.~\ref{fig:fig6}.

Apart from extending the observational baseline to an epoch of just over 60,000, two differences are apparent when Fig.~\ref{fig:fig6} is compared with Fig.~\ref{fig:fig4}. Firstly, the six early photographic observations from the 1930s no longer lie close to the 51.7 year LTT curve. As discussed previously, this results from the revised epoch assignments adopted by Nelson. Secondly, and more significantly, the observations obtained since the end of the dataset used by Li-2015 progressively depart from the predicted 51.7 year LTT variation. The extended observational baseline therefore does not support a continuation of the 51.7 year cyclic variation in the form proposed by Li-2015.

This does not in itself exclude the presence of an additional body in the TY UMa system; rather, it indicates that the orbital parameters derived from the earlier \(O - C\) dataset do not adequately predict the subsequent times of minimum. The longer observational baseline may therefore require a revised model of the period variations.

\subsection{10 year LTT}

Li-2015 identified a second, much shorter cyclic variation after removal of the secular and 51.7 year terms. This variation, derived principally from the more precise photoelectric and CCD timings, had a period of approximately 10 years and was interpreted as evidence for a fourth component in the system.

\begin{figure}[htbp]
  \centering
  \includegraphics[width=0.88\linewidth]{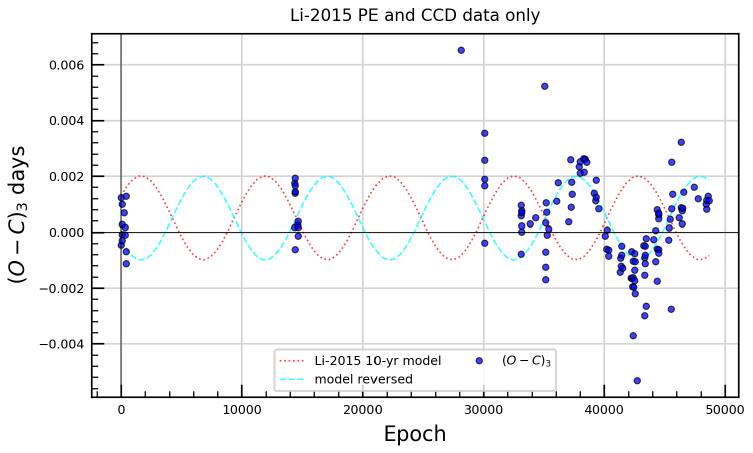}
  \caption{The Li-2015 10 year model (red-dotted line) plotted against the $(O-C)_3$ data taken directly from the Li-2015 data (PE and CCD data only). The blue dashed line is the re-fitted model.}
  \label{fig:fig7}
\end{figure}

Before testing the Li-2015 model for the fourth body against the new dataset, the Li-2015 published dataset was used to reproduce their Fig.~\ref{fig:fig5}. This required the use of Eq.~(\ref{eq:eq4}) from the Li-2015 paper. The red dotted line in Fig.~\ref{fig:fig7} shows the result of plotting the Li-2015 Eq.~(\ref{eq:eq4}) against the \((O - C)_{3}\) data points taken directly from the machine-readable data file. It is clear that the model does not fit the data points in the same way as shown in Fig.~\ref{fig:fig6} from Li-2015.

A fit to the Li-2015 machine-readable \((O - C)_{3}\) data was made, keeping the published amplitude and frequency fixed while allowing the phase and zero-point offset to vary. This gave a phase of \(210.3{^\circ}\ \) and an offset of \(0.000501\ d\). The fitted offset agrees closely with the published value of \(0.00051\ d,\) while the fitted phase of \(210.3{^\circ}\ \) is only \(1.5{^\circ}\ \)from \(31.8{^\circ} + 180{^\circ} = 211.8{^\circ}\), strongly indicating that the discrepancy is equivalent to a reversal of the sign of the sinusoidal term. The machine-readable data are therefore consistent with the published phase if the sign of the sinusoidal term is reversed. The adjusted equation, shown in Eq.~(\ref{eq:eq4}), is plotted in Fig.~\ref{fig:fig7} as the blue dashed line. When compared with Fig.~\ref{fig:fig6} in Li-2015, the individual data points in Fig.~\ref{fig:fig7} show appreciably greater scatter about the model curve. At least part of this difference may result from the limited precision of the values supplied in the machine-readable data file.

\begin{equation}
(O - C)_{3} = 0.000501 - 0.0015{\sin(}{0.0350E + 30.3{^\circ}\ )\ }
\label{eq:eq4}
\end{equation}

\begin{figure}[htbp]
  \centering
  \includegraphics[width=0.88\linewidth]{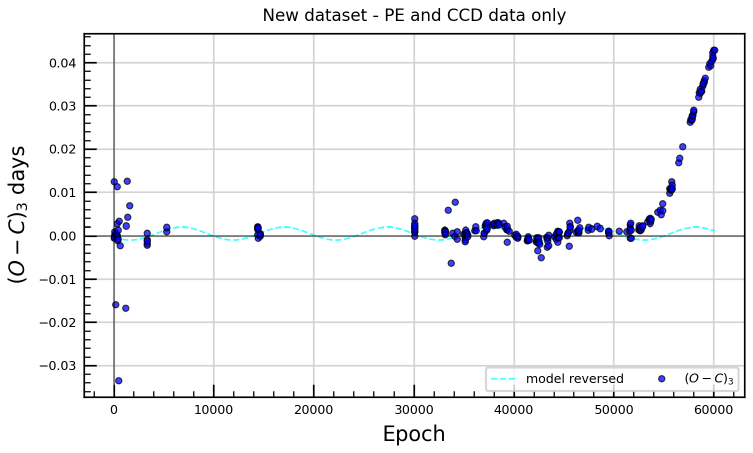}
  \caption{The revised 10 year LTT model from Eq.~(\ref{eq:eq4}) plotted against the extended PE and CCD dataset}
  \label{fig:fig8}
\end{figure}

Application of the revised 10 year model to the extended PE and CCD dataset is shown in Fig.~\ref{fig:fig8}. The more recent \((O - C)_{3}\) values depart substantially from the predicted cyclic variation, with a pronounced upward trend becoming apparent after approximately epoch 50,000. This departure cannot, however, be interpreted independently as a failure of the proposed 10 year LTT variation, since the calculation of \((O - C)_{3}\) includes subtraction of the 51.7 year LTT term which, as shown above, no longer provides an adequate description of the extended dataset. The later \((O - C)_{3}\) residuals therefore contain the accumulated failure of the earlier model as well as any behaviour associated with the proposed 10 year variation.

\subsection{The 10 year Variation Revisited}

Looking again at Fig.~\ref{fig:fig8} the pronounced upward trend from just after epoch 50,000 makes it difficult to see if the approximate 10 year period is present in the new data. Since \((O - C)_{3}\) is derived only after subtracting the secular term and the 51.7 year LTT term, once the 51.7 year model stops following the data, the short-period residuals may become contaminated by the large-scale deviation as seen in Fig.~\ref{fig:fig8}, and it is this issue that is addressed in this section of the analysis.

There is good PE and CCD data coverage from just after epoch 30,000 and therefore analysing the dataset with \(E\  \geq 30,000\) gives the longest useful homogeneous high-precision baseline of almost 30 years. Tests were made by progressively truncating the cut-off to 35,000 and then 40,000 but it was concluded that this reduced the leverage for detecting a decade-scale variation and finally the figure of 30,000 was adopted. The resulting linear and quadratic ephemerides are shown in Eq.~(\ref{eq:eq5}) and Eq.~(\ref{eq:eq6}) respectively.

\begin{equation}
BTDB_{lin} = 2439532.1542361 + \ 0.35455300E\
\label{eq:eq5}
\end{equation}

\begin{equation}
\mathrm{BTDB}_{\mathrm{quad}}
= 2439532.5114234
+ 0.35453680E
+ 1.7658 \times 10^{-10} E^{2}
\label{eq:eq6}
\end{equation}

\begin{figure}[htbp]
  \centering
  \includegraphics[width=0.88\linewidth]{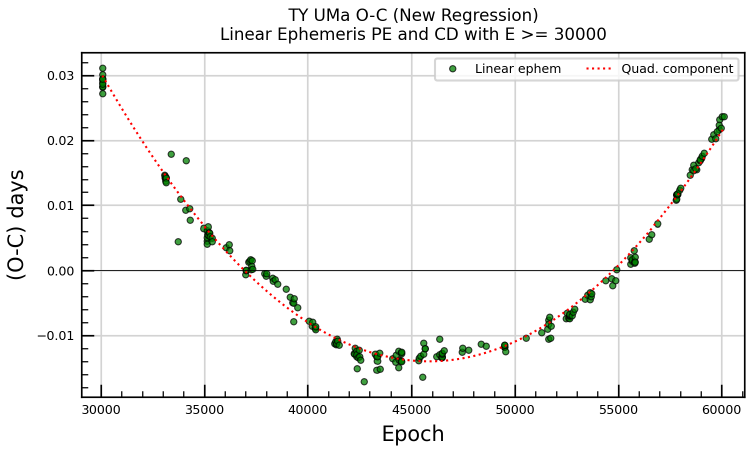}
  \caption{New O -- C from the linear ephemeris using just the data where $E \geq 30{,}000$. The quadratic secular trend is shown by the red dotted line.}
  \label{fig:fig9}
\end{figure}

Fig.~\ref{fig:fig9} shows a newly calculated O -- C from the linear ephemeris, Eq.~(\ref{eq:eq5}), with the secular trend from the best quadratic fit where the regression was calculated on just this filtered set of data. 

\begin{figure}[htbp]
  \centering
  \includegraphics[width=0.88\linewidth]{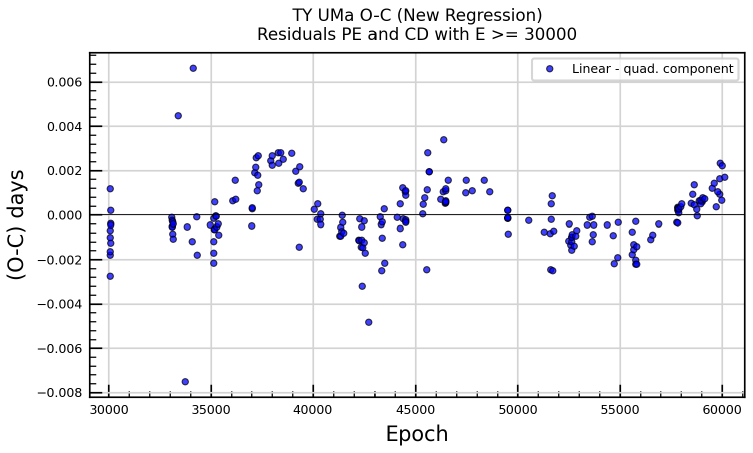}
  \caption{The residuals obtained by subtracting the quadratic component from the linear O -- C data points using the new linear regression with just the data where $E \geq 30{,}000$.}
  \label{fig:fig10}
\end{figure}

The residuals are calculated by subtracting the quadratic secular trend from the linear O -- C values and are plotted in Fig.~\ref{fig:fig10} where an alternating positive and negative structure at the \(\sim 10^{- 3}\) day level can be seen.

To investigate the residual variation visible in Fig.~\ref{fig:fig10} without assuming the period reported by Li-2015, a least-squares sinusoidal period search was performed (cf. \citealt{lomb1976least}; \citealt{scargle1982studies}). For each trial modulation period \(P_{\mathrm{mod}}\), expressed in binary epochs, the angular frequency was calculated as   \(\omega = 2\pi/P_{\mathrm{mod}}\)  and the O -- C values were fitted by linear least squares using the simultaneous quadratic-plus-sinusoidal model shown in  Eq.~(\ref{eq:eq7}).  A total of 1,000 trial periods were tested in the range of 5,000 to 17,000 epochs (4.85 to 16.60 years at a resolution of 4.26 d). For each trial period, the five coefficients \(C_{0}, C_{1}, C_{2}, a\) and \(b\) were determined together, rather than fitting the quadratic and sinusoidal components sequentially. Since the modulation period is also determined by the search, the complete model has six fitted parameters.

\begin{equation}
\ (O - C)_{1}(E) = C_{0} + C_{1}E + C_{2}E^2 + a\sin(\omega E) + b\cos(\omega E)\
\label{eq:eq7}
\end{equation}

where \(E\) is the binary epoch number. Thus \(\omega\) is expressed in radians per epoch and \(\omega E\) is a phase angle in radians. The root mean square (RMS) of the residuals was calculated for each trial period, and the period giving the minimum RMS was adopted as the preferred modulation period. The sine and cosine coefficients of this best fit were subsequently converted to the equivalent sinusoidal, \(A\sin(\omega E + \phi\)), where the semi-amplitude and phase are:

\[A = \ \sqrt{a^{2} + \ b^{2}},\ \ \phi = atan2(b,a)\]

\begin{figure}[htbp]
  \centering
  \includegraphics[width=0.88\linewidth]{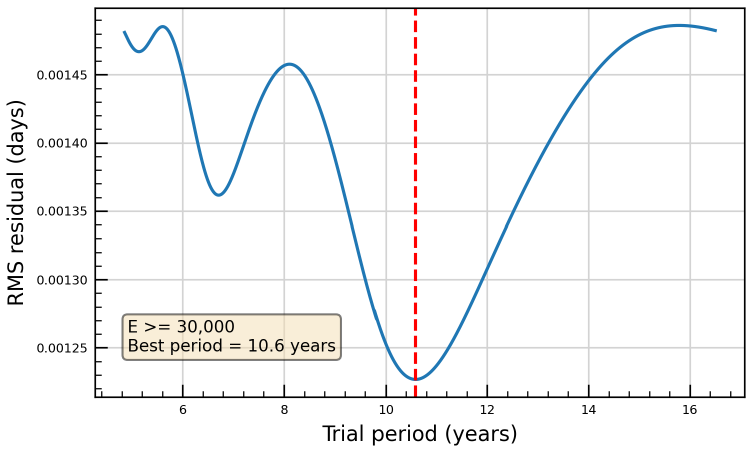}
  \caption{The results from the trial period scan on the $E \geq 30{,}000$ dataset illustrating the best period fit to the residuals shown in Fig.~\ref{fig:fig10}.}
  \label{fig:fig11}
\end{figure}

For the \(E\  \geq 30,000\) dataset, this yielded \(P_{mod}\ \)= 10909.9 epochs having the lowest RMS value of 0.00122673. Using the binary orbital period \(P_{bin}\ \)= 0.35453680 d, this corresponds to approximately 10.6 years. This is close to the approximate 10 year variation reported by Li-2015 and was obtained independently, without adopting the Li-2015 period as an input to the search. The results of the trial period scan are shown in Fig.~\ref{fig:fig11}.

\begin{table}[htbp]
\centering
\caption{Parameters of the best-fitting sinusoidal model corresponding to the preferred period of 10.6 years.}
\label{tab:sinfit}
\begin{tabular}{ll}
\hline
Parameter & Value \\
\hline
Period & 10909.9 epochs \\
Period & 10.6 yr \\
Semi-amplitude $A$ & 0.0012464 d \\
Phase $\phi$ & $-1.1506$ rad \\
\hline
\end{tabular}
\end{table}

The sinusoidal component of the best-fitting simultaneous model, after subtraction of its quadratic component, is given by Eq.~(\ref{eq:eq8})

\begin{equation}
\ (O - C)_{res}(E) = 0.0012464\sin\left( \frac{2\pi E}{10909.9} - 1.1506 \right)\ d
\label{eq:eq8}
\end{equation}

where \(E\) is the binary epoch number. The fitted modulation period of \(10909.9\ epochs\ \)corresponds to \(10.6\ yr\) using \(P_{bin} = 0.3545368\ d\) and the semi-amplitude is \(0.0012464\ d\ (108\ s)\).

\begin{figure}[htbp]
  \centering
  \includegraphics[width=0.88\linewidth]{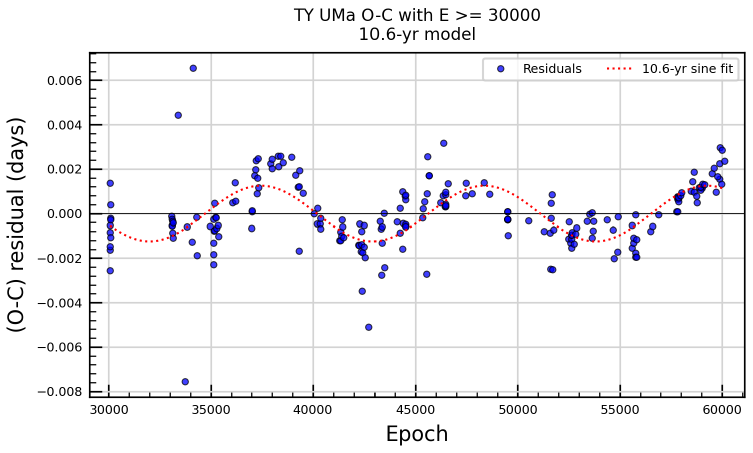}
  \caption{O -- C residuals for TY UMa for epochs $E \geq 30{,}000$, following subtraction of the quadratic component determined by the simultaneous quadratic-plus-sinusoidal least-squares fit. The red dotted curve represents the fitted sinusoidal component with a modulation period of 10.6 years.}
  \label{fig:fig12}
\end{figure}

Eq.~(\ref{eq:eq8}) is plotted alongside the O -- C residuals in Fig.~\ref{fig:fig12}.

Having determined the preferred modulation period of 10.6 years, the authors performed additional tests to assess the statistical evidence for this periodic variation. First, a quadratic-only model, consisting of the first three terms of  Eq.~(\ref{eq:eq7}), was fitted to the same dataset. The resulting root mean square (RMS) residual was compared with that obtained from the full quadratic-plus-sinusoidal model. The results are summarised in Table \ref{tab:models}. The full model reduced the RMS residual by 17.6\% and the residual sum of squares (RSS) by 32.2\%.

Additionally, the Bayesian Information Criterion (BIC) was calculated for both models. The BIC is a statistical measure used to compare competing models, balancing goodness-of-fit against model complexity. It penalises models containing additional free parameters, thereby discouraging overfitting. The quadratic-only model has three free parameters (k=3), whereas the full quadratic-plus-sinusoidal model has six (k=6), including the modulation period.

The resulting BIC values are presented in Table 2. A lower BIC indicates the preferred model, and the difference between the two values, $\Delta$BIC = 67.37, provides a measure of the strength of this preference. Conventionally, a difference greater than 10 is regarded as very strong evidence favouring the model with the lower BIC. In this case, the BIC comparison strongly favours the full quadratic-plus-sinusoidal model.

To further assess the significance of the full model, a Monte Carlo residual-permutation test was performed using 1,000 simulated datasets generated from the quadratic-only model. For each simulation, both models were refitted and the full modulation-period search repeated over the range 5,000 to 17,000 epochs. None of the simulations produced an RSS reduction as large as the observed 32.18\%, giving an empirical permutation p-value of approximately 0.001. This result provides further statistical support for an additional periodic component, subject to the assumptions of the permutation test.

\begin{table}[htbp]
\centering
\caption{A summary of the comparison of the quadratic-only and quadratic-plus-sinusoid models.}
\label{tab:models}
\vspace{2mm}
\begin{tabular}{llll}
\hline
Parameter & Quadratic only & Quad. plus sinusoid & Units \\
\hline
Number of minima & 215 & 215 &  \\
Number of fitted parameters & 3 & 6 &  \\
RMS residual & 0.00148957 & 0.00122673 & d \\
RMS reduction & -- & 17.6 & \% \\
Residual sum of squares (RSS) & 0.00047705 & 0.00032354 & $\mathrm{d}^2$ \\
RSS reduction & -- & 32.2 & \% \\
Bayesian Information Criterion (BIC) & -2782.87 & -2850.24 & \\
\hline
\end{tabular}
\end{table}

\section{Conclusions}

The extended times-of-minimum dataset for TY UMa demonstrates that the period behaviour of the system remains complex. Re-examination of the historical data has highlighted the importance of epoch assignment, particularly amongst the earliest photographic observations, while reproduction of the two cyclic models proposed by Li-2015 clarified the treatment of the constant term in their Eq.~(\ref{eq:eq3}) and identified an apparent sign discrepancy between their published 10 year expression and the numerical behaviour represented by their machine-readable data.

More importantly, the additional observations obtained since the Li-2015 study are not adequately described by their secular plus 51.7 year and 10 year cyclic model. This does not rule out the presence of additional components in the TY UMa system, but the longer observational baseline indicates that the orbital parameters derived from the earlier dataset are no longer sufficient to describe its period variations. Continued times-of-minimum observations will be valuable in determining whether the subsequent behaviour can be represented by revised cyclic terms or requires a different interpretation.

An independent re-analysis of the extended PE and CCD minima, using a simultaneous quadratic-plus-sinusoidal least-squares fit, recovers a residual modulation with a preferred timescale of 10.6 years, consistent with the approximately 10 year variation previously reported by Li-2015. The inclusion of this periodic component reduces the residual sum of squares by 32.2\% compared with a quadratic-only model, while the Bayesian Information Criterion strongly favours the combined model. A Monte Carlo residual-permutation test provides further statistical support for the modulation. Nevertheless, its physical origin remains uncertain, and continued observations will be necessary to establish whether the apparent periodicity persists.

\section{Acknowledgements}
We thank the anonymous referees for their careful reading of the paper and for providing insightful comments that improved the clarity and presentation of this work.

\bibliographystyle{plainnat}
\bibliography{ty_uma}

\clearpage
\appendix

\renewcommand{\thesection}{Appendix \Alph{section}:}
\renewcommand{\thetable}{\Alph{section}\arabic{table}}

\section{New CCD observations}

\begin{table}[H]
\centering
\caption{The 26 new CCD observations presented in this paper.
The filter type IRB is a luminance filter with IR-blocking.}
\label{tab:new_ccd}
\begin{tabular}{rrrll}
\hline
BJD$-2450000$ & Epoch & Uncertainty (d) & Filter & Telescope \\
\hline
9975.694215  & 57660.0 & 0.000105 & IRB & 104mm OG, PixelSkies, Castillejar, Spain \\
9994.486222  & 57713.0 & 0.000145 & IRB & 104mm OG, PixelSkies, Castillejar, Spain \\
10018.591895 & 57781.0 & 0.000157 & IRB & 104mm OG, PixelSkies, Castillejar, Spain \\
10032.420272 & 57820.0 & 0.000104 & IRB & 104mm OG, PixelSkies, Castillejar, Spain \\
10032.596895 & 57820.5 & 0.000082 & IRB & 104mm OG, PixelSkies, Castillejar, Spain \\
10051.388881 & 57873.5 & 0.000106 & V   & 235mm, Ham Observatory, West Sussex, UK \\
10051.566337 & 57874.0 & 0.000063 & V   & 235mm, Ham Observatory, West Sussex, UK \\
10084.540252 & 57967.0 & 0.000073 & IRB & 280mm, PixelSkies, Castillejar, Spain \\
10101.559134 & 58015.0 & 0.000125 & IRB & 280mm, PixelSkies, Castillejar, Spain \\
10264.655545 & 58475.0 & 0.000079 & V   & 235mm, Ham Observatory, West Sussex, UK \\
10296.566140 & 58565.0 & 0.000089 & IRB & 280mm, PixelSkies, Castillejar, Spain \\
10319.435515 & 58629.5 & 0.000087 & IRB & 280mm, PixelSkies, Castillejar, Spain \\
10319.611888 & 58630.0 & 0.000093 & IRB & 280mm, PixelSkies, Castillejar, Spain \\
10359.676698 & 58743.0 & 0.000057 & V   & 235mm, Ham Observatory, West Sussex, UK \\
10406.478671 & 58875.0 & 0.000079 & IRB & 280mm, PixelSkies, Castillejar, Spain \\
10435.552275 & 58957.0 & 0.000073 & V   & 235mm, Ham Observatory, West Sussex, UK \\
10435.552415 & 58957.0 & 0.000061 & IRB & 280mm, PixelSkies, Castillejar, Spain \\
10467.462725 & 59047.0 & 0.000052 & IRB & 280mm, PixelSkies, Castillejar, Spain \\
10505.400356 & 59154.0 & 0.000068 & IRB & 280mm, PixelSkies, Castillejar, Spain \\
10630.559722 & 59507.0 & 0.000081 & IRB & 235mm, Ham Observatory, West Sussex, UK \\
10664.597500 & 59603.0 & 0.000093 & IRB & 235mm, Ham Observatory, West Sussex, UK \\
10701.470442 & 59707.0 & 0.000106 & IRB & 280mm, PixelSkies, Castillejar, Spain \\
10727.708417 & 59781.0 & 0.000101 & IRB & 280mm, PixelSkies, Castillejar, Spain \\
10760.682881 & 59874.0 & 0.000159 & IRB & 280mm, PixelSkies, Castillejar, Spain \\
10793.655818 & 59967.0 & 0.000278 & IRB & 280mm, PixelSkies, Castillejar, Spain \\
10846.485986 & 60116.0 & 0.000220 & V   & 235mm, Ham Observatory, West Sussex, UK \\
\hline
\end{tabular}
\end{table}

\end{document}